\documentclass[superscriptaddress,aps,pra,twocolumn,showpacs,nofootinbib,longbibliography,notitlepage,floatfix]{revtex4-2}

\usepackage{amsmath}
\usepackage{graphicx}
\usepackage{txfonts,color}
\usepackage[normalem]{ulem}
\usepackage{booktabs}
\usepackage{dsfont}
\usepackage{soul}

\newcommand{\ket}[1]{| #1 \rangle}
\newcommand{\bra}[1]{\langle #1 |}

\usepackage[unicode=true,pdfusetitle,
 bookmarks=false,
 breaklinks=false,pdfborder={0 0 1},backref=false,colorlinks=false]
 {hyperref}
\usepackage[dvipsnames]{xcolor}
 \hypersetup{colorlinks=true,citecolor=NavyBlue,filecolor=black,linkcolor=NavyBlue,urlcolor=NavyBlue}
 
 \usepackage{orcidlink}

\makeatletter
\def\bibsection{%
   \par
   \begingroup
    \baselineskip26\p@
    \bib@device{\hsize}{72\p@}%
   \endgroup
   \nobreak\@nobreaktrue
   \addvspace{19\p@}%
  }%
\makeatother

\begin{document}
\title{Quantum computer simulation of critical mean-field systems:\\Third-order exceptional point and Kibble-Zurek mechanism}
\author{R. Puebla}
\email{rpuebla@fis.uc3m.es}
\affiliation{Department of Physics, Universidad Carlos III de Madrid, Avda. de la Universidad 30, 28911 Legan{\'e}s, Spain}

\author{F. J. Gómez-Ruiz}
\affiliation{Department of Physics, Universidad Carlos III de Madrid, Avda. de la Universidad 30, 28911 Legan{\'e}s, Spain}

\author{E. Torrontegui}
\email{eriktorrontegui@gmail.com}
\affiliation{Department of Physics, Universidad Carlos III de Madrid, Avda. de la Universidad 30, 28911 Legan{\'e}s, Spain}

\begin{abstract}

Exceptional-point dynamics and the Kibble-Zurek mechanism are two paradigmatic non-equilibrium phenomena of critical quantum systems, yet both pose major challenges for digital quantum simulation. While the former requires non-Hermitian evolution incompatible with standard unitary circuits, capturing the latter requires simulating time evolution across large system sizes, where Trotterization incurs prohibitive circuit depths. Here we overcome both obstacles for mean-field critical systems by a single compact algebraic encoding. The SU(1,1) structure of the effective low-energy Hamiltonian, shared by the Lipkin-Meshkov-Glick and quantum Rabi models, reduces the critical dynamics to a three-observables non-Hermitian evolution. Combined with a unitary dilation using one auxiliary qubit, this yields a three-qubit circuit with depth independent of the simulated evolution time. On an IBM Quantum computer, we demonstrate the sharp dynamical transition induced by a third-order exceptional point and verify universal Kibble-Zurek scaling for the residual energy, including non-linear quench ramps with continuously tunable exponents. The latter constitutes the first digital quantum demonstration of controllable Kibble-Zurek scaling in a mean-field quantum phase transition, with the tunable ramp exponent providing a stringent and nontrivial test of universality. The encoding provides a scalable route toward larger non-Hermitian critical systems.

\end{abstract}

\maketitle

\section{Introduction}

Understanding the rich physics exhibited by quantum many-body systems remains a central goal of modern physics~\cite{Amico:08,Eisert:15}. Among its various facets, out-of-equilibrium dynamics has attracted considerable interest over past decades, particularly in revealing novel phenomena that emerge when systems undergo critical behavior, such as 
exceptional points~\cite{Ashida2020} (EPs) and near quantum phase transitions (QPTs)~\cite{Sachdev,Vojta:03,Dziarmaga:10}.  
In this framework, the Kibble–Zurek (KZ) mechanism~\cite{Kibble:76,Zurek:85,Zurek:96,Zurek:05,Dziarmaga:05,Damski:05,Schutzhold2006,Uhlmann2007,Uhlmann2010,Uhlmann2010b,delCampo:14,GomezRuiz:20,Higuera:22,Jafari2026,Jafari2026b,Najafzadeh2026} serves as a primary paradigm connecting universal out-of-equilibrium dynamics to static equilibrium properties.

Realizing and controlling exceptional-point dynamics in physical platforms is challenging, as dissipation and noise are difficult to separate from the engineered non-Hermitian terms. Similarly, accessing critical dynamics in large-scale many-body systems requires a degree of isolation and controllability that remains experimentally demanding, even as recent works have demonstrated the feasibility
of various platforms to access critical dynamical features~\cite{Zibold:10,Baumann:10,Kim:10,Islam:11,Islam:13,Jurcevic:14,Jurcevic:17,Zhang:17,Zhang:17b,Muniz2020,Champion2025,CastilloMoreno2026}. Quantum criticality can also manifest in systems with just a few degrees of freedom~\cite{Hwang:15,Hwang:16,Puebla:16,Puebla:17,Puebla:20b,Liu:17}, albeit under extreme parameter regimes that may challenge a precise and controllable observation of their critical features~\cite{Cai:21,Wu2024}. Digital quantum computers offer a unified route to both challenges~\cite{Daley2022,Dborin2022,Kiss2025,Fauseweh2024}, although they rely on mappings to effectively simulate the target dynamics. Such encodings can incur substantial resource overhead, driven by deep circuits and high gate complexity that become especially problematic for larger  systems and Trotterized time evolution~\cite{Childs:21,Fauseweh2024,Gentinetta:25}.

In this work we detail a compact algebraic encoding for the  simulation of critical dynamics of mean-field systems in a quantum digital
computer. In particular, we focus on the many-body system with all-to-all interactions known as the Lipkin-Meshkov-Glick (LMG) model~\cite{Lipkin:65,Ribeiro:07,Ribeiro:08} and the quantum Rabi model (QR), both sharing the same universality class~\cite{Hwang:15,Puebla:16,Puebla:17,Puebla:20b}. Their effective low-energy description requires only two qubits, albeit under non-Hermitian evolution; a unitary dilation with one auxiliary qubit renders this compatible with standard gate-based hardware. Using a rescaled time variable or an algebraic decomposition of the time-evolution operator, the resulting circuit depth is independent of the simulated evolution time, circumventing Trotter overheads. We exploit this to demonstrate two critical phenomena: the sharp dynamical transition induced by a third-order EP, inaccessible in Hermitian analog simulations~\cite{Champion2025}, and universal KZ scaling beyond linear ramps~\cite{Kiss2025}, constituting the first digital quantum demonstration of controllable KZ scaling in a mean-field quantum phase transition. All the results presented here correspond to real experiments using IBM Quantum computers~\cite{qiskit2024}, in particular, employing \verb|ibm_fez| v1.3.37, and are compared to the ideal scenario.

The article is organized as follows. In Sec.~\ref{s:LR} we introduce the two critical systems and their shared effective Hamiltonian. In Sec.~\ref{s:DQC} we detail the simulation protocol and present results for the exceptional point (Sec.~\ref{ss:EP}) and the Kibble-Zurek mechanism (Sec.~\ref{ss:KZ}). The main conclusions are provided in Sec.~\ref{s:conc}.

\section{Critical mean-field systems}\label{s:LR}

We consider two critical systems belonging to the mean-field universality class, the LMG and QR models, which admit an equivalent effective low-energy description in the limit where they become critical, i.e. when they display a QPT~\cite{Sachdev}.

The LMG describes a set of $N$ spin-$\frac{1}{2}$ particles with an all-to-all interaction~\cite{Lipkin:65,Ribeiro:07,Ribeiro:08}. Using the collective-spin representation $\hat{J}_{x,y,z}$, such that $[\hat{J}_i,\hat{J}_j]=i\epsilon_{ijk}\hat{J}_k$ with $i,j,k\in\{x,y,z\}$, its Hamiltonian can be written as
\begin{align}\label{eq:HLMG}
    \hat{H}_{\rm LMG}=-\omega_0 \hat{J}_z -\frac{g^2 \omega_0}{N}\hat{J}_x^2.
\end{align}
Note that we set $\hbar=1$ throughout the article. 
Here $\omega_0$ denotes the local energy scale while $g$ controls the spin-spin interaction in the $x$ direction.  
The LMG model features a second-order QPT at $g_c=1$ in the thermodynamic limit $N\rightarrow \infty$, that separates a paramagnetic ($g<g_c$) from a ferromagnetic phase ($g>g_c$)~\cite{Ribeiro:07,Ribeiro:08}.

The QR model involves only a spin-$\frac{1}{2}$ that interacts with a single-bosonic mode, described in terms of the standard Pauli matrices $\hat{\sigma}_{x,y,z}$ and annihilation and creation operators $\hat{a},\hat{a}^\dagger$ such that $[\hat{a},\hat{a}^\dagger]=1$, respectively. The Hamiltonian reads as
\begin{align}\label{eq:HQR}
    \hat{H}_{\rm QR}=\frac{\Omega}{2}\hat{\sigma}_z+\omega_0 \hat{a}^\dagger\hat{a}-\lambda \hat{\sigma}_x(\hat{a}+\hat{a}^\dagger),
\end{align}
where $\Omega$ and $\omega_0$  are the natural frequencies of the spin and bosonic mode, respectively, while $\lambda$ corresponds to the interaction strength between them. As shown in Ref.~\cite{Hwang:15}, the QR model exhibits a superradiant QPT at a critical value $\lambda_c=\sqrt{\Omega\omega_0}/2$ when the frequency ratio $\Omega/\omega_0$ becomes infinitely large. It is convenient to define a renormalized coupling strength $g\equiv 2\lambda /\sqrt{\Omega\omega_0}$, so that $g_c=1$, and the ratio $\eta\equiv \Omega/\omega_0$. Hence, the QR becomes critical in the very particular parameter regime of infinitely detuned but strongly coupled spin-boson system, $\eta\rightarrow \infty$ and $\lambda\rightarrow \infty$, but keeping the ratio $\lambda/(\sqrt{\eta}\omega_0)$ finite. In this regime, its ground-state is divided into two distinct phases separated by a second-order QPT~\cite{Hwang:15}: non-polarized spin and low bosonic excitations for $g<g_c$, and polarized spin and large excitations for $g>g_c$.

\subsection{Low-energy effective model}

Both models feature a second-order QPT belonging to the mean-field universality class~\cite{Hwang:15,Puebla:20,Abah:22}. Their low-energy physics can be described in terms of a simple quantum harmonic oscillator, exact in the strict thermodynamic limit $N\rightarrow \infty$ for the LMG~\cite{Ribeiro:07}, or for $\eta\rightarrow \infty$  in the QR model~\cite{Hwang:15}. Both low-energy descriptions are standard, but for completeness we refer to App.~\ref{app:longrange2qho} for details. In particular, the spin $\hat{J}$ in the subspace of maximum angular momentum  of the LMG can be mapped to a collective bosonic excitation  upon a Holstein-Primakoff transformation~\cite{Ribeiro:07}, while the QR adopts an equivalent form upon a Schrieffer-Wolff transformation and projection onto the low-energy spin state~\cite{Hwang:15}. In both cases, the resulting effective quantum harmonic oscillator reads as
\begin{align}\label{eq:Heff}
    \hat{H}=\frac{\hat{p}^2}{2m}+\frac{1}{2}m\omega^2 \hat{q}^2,
\end{align}
where $\hat{q}=(\hat{a}+\hat{a}^\dagger)/\sqrt{2m\omega_0}$ and  $\hat{p}=i(\hat{a}^\dagger-\hat{a})\sqrt{m\omega_0/2}$ satisfy $[\hat{q},\hat{p}]=i$. The frequency $\omega$ is related to the coupling $g$ by
\begin{align}\label{eq:w}
    \omega=\omega_0\sqrt{1-g^2},
\end{align}
which restricts the validity of the low-energy effective description $\hat{H}$ to $0\leq g\leq 1$ covering the paramagnetic phase of both LMG and QR models. The critical properties follow directly from Eq.~\eqref{eq:w}, in particular, the energy  gap between the ground and first excited states is $\Delta(g)=\omega$, which closes at the QPT as $\Delta(g)\sim|g-g_c|^{z\nu}$ with $z$ and $\nu$ the relaxation and correlation length critical exponents~\cite{Sachdev}. This gives $z\nu=1/2$, the characteristic exponent of the mean-field 
universality class. The effective description~\eqref{eq:Heff}, a harmonic oscillator of vanishing frequency at the critical point, is the key structural property that enables a compact digital simulation, as we now explain.

\section{Critical dynamics in a quantum computer}\label{s:DQC}

Having established the effective low-energy Hamiltonian \eqref{eq:Heff}, we now present the quantum computer simulation of its critical dynamics. The central observation is that the Hamiltonian \eqref{eq:Heff} is quadratic in bosonic operators, so its dynamics closes on the SU(1,1) algebra spanned by three operators. This algebraic closure leads to a non-Hermitian time evolution for the relevant expectation values, which can be encoded in a two-qubit state. A single auxiliary qubit suffices to perform a unitary dilation, rendering the simulation compatible with standard gate-based hardware. Crucially, the resulting circuit depth is independent of the simulated evolution time, a key advantage over Trotterized approaches. We use this framework to demonstrate two phenomena: the dynamics of a third-order exceptional point (Sec.~\ref{ss:EP}) and the Kibble-Zurek mechanism with non-linear ramps (Sec.~\ref{ss:KZ}). 

To this end, we span the SU(1,1) algebra making use of the Hamiltonian, Lagrangian, and the $\hat{q},\hat{p}$ anti-commutator, i.e.
\begin{align}
    \hat{V}_1&\equiv\hat{H},\\
    \hat{V}_2&\equiv \hat{L}=\hat{H}-m\omega^2(t)\hat{q}^2,\\
    \hat{V}_3&\equiv \hat{D}=\omega(t)(\hat{q}\hat{p}+\hat{p}\hat{q})/2.
\end{align}
That is, the operators $\hat{V}_i$ fulfill
\begin{align}
    [\hat{V}_i,\hat{V}_j]=\sum_{k=1}^3 f_{i,j}^k \hat{V}_k,
\end{align}
with $f_{i,j}^k$ the SU(1,1) structure constants. In this manner, the Heisenberg picture for the dynamics of $\hat{V}_j$ with $j=1,2,3$,
\begin{align}
    \frac{d\hat{V}_j}{dt}=\frac{\partial \hat{V}_j}{\partial t}+i[\hat{H},\hat{V}_j], 
\end{align}
results in a set of coupled differential equations. In particular, defining the adiabatic parameter
\begin{equation}\label{eq:mu}
    \mu(t)\equiv\bigg[\frac{1}{\omega^2(t)}\bigg]\frac{d\omega(t)}{dt},
\end{equation}
we find
\begin{align}\label{eq:dHdt}
    \frac{d\hat{H}}{dt}&=\omega(t)\mu(t)(\hat{H}-\hat{L}),\\ \label{eq:dLdt}
    \frac{d\hat{L}}{dt}&=-2\omega(t) \hat{D}-\omega(t)\mu(t)(\hat{H}-\hat{L}),\\ \label{eq:dDdt}
    \frac{d\hat{D}}{dt}&=2\omega(t) \hat{L}+\omega(t)\mu(t) \hat{D}.
\end{align}

The dynamics under $g(t)$ that modulates $\omega(t)$ according to Eq.~\eqref{eq:w}, will be solved in a quantum computer by implementing the evolution of the expectation values of the three-dimensional and real array $\vec{v}(t)=\left(\langle \hat{H}(t)\rangle,\langle \hat{L}(t)\rangle, \langle \hat{D}(t)\rangle \right)^T$. For that, it is convenient to write Eqs.~\eqref{eq:dHdt}-\eqref{eq:dDdt} as
\begin{align}\label{eq:dvdt}
    \frac{d\vec{v}(t)}{dt}=-iA(t)\vec{v}(t),
\end{align}
with a complex-valued $3\times 3$ matrix $A(t)$,
\begin{align}\label{eq:Amatrix}
A(t)=\begin{pmatrix} i \omega(t)\mu(t) & -i \omega(t)\mu(t) & 0 \\
    -i \omega(t)\mu(t) & i\omega(t)\mu(t) & -2i\omega(t)\\
    0 & 2i\omega(t) & i\omega(t)\mu(t)
    \end{pmatrix}.
\end{align}
Given that $A^\dagger(t)\neq A(t)$, the dynamics dictated by Eq.~\eqref{eq:dvdt} follows a non-Hermitian time-evolution.

\subsection{Third-order exceptional point}\label{ss:EP}

On IBM Quantum hardware, we demonstrate that the dynamics of the non-Hermitian system governed by Eq.~\eqref{eq:dvdt} is sharply separated into two regimes by a third-order exceptional point that separates an oscillatory dynamics of the observables $\vec{v}(t)$ from a monotonic exponential behavior in full agreement with the analytical structure identified in Ref.~\cite{Uzdin2013}. These non-Hermitian transitions are not directly accessible in unitary quantum simulators and instead require an engineered realization~\cite{Gonzalez:26}.  Here the exceptional point is probed by setting a constant adiabatic parameter, $\mu(t) = \mu$ for all $t$, which corresponds to a coupling $g(t)$ of the form
\begin{align}
g(t)=\sqrt{1-\frac{1}{(1-\mu \omega_0 t)^2}},
\end{align}
or equivalently to a frequency $\omega(t)=\omega_0/(1-\mu\omega_0 t)$ (cf. Eq.~\eqref{eq:mu}), 
with $\omega(t=0)=\omega_0$ and $g(t=0)=0$. As we discuss below, here we restrict to non-positive adiabatic parameters $\mu\leq 0$, corresponding to expansion evolutions $\omega(t)\leq \omega_0$, or similarly, a time-dependent control approaching the critical point $g(t\rightarrow \infty)=1$. The parameter $\mu$ determines the degree of adiabaticity of the process. For $\mu\rightarrow 0$ the dynamics is adiabatic and the system follows the instantaneous eigenstates of the Hamiltonian~\eqref{eq:Heff}, thus, the initial  ground state of $H(0)$ is connected with the ground state of $H(T)$ at expense of $T\rightarrow\infty$, being $T$ the final time. On the other hand, for $\mu\rightarrow-\infty$ the system is not able to adapt to the fast time-modulation of $g(t)$. These two extreme scenarios are separated by an exceptional point where the dynamics of the system suffers a drastic change.

To study the dynamics of the system, it is convenient to define a new time variable $\tau=(1/\mu)\log[\omega(t)/\omega_0]$, which corresponds to $t=(1-e^{-\mu \tau})/(\mu \omega_0)$, so that $\omega(t)=d\tau/dt$. In this manner, Eq.~\eqref{eq:dvdt} greatly simplifies to
\begin{equation}
    \label{eq:dvdtau}
    \frac{d\vec v(\tau)}{d\tau}=-iA_\tau \vec v(\tau),
\end{equation}
where the matrix $A_\tau$ is $\tau$ independent,
\begin{equation}\label{eq:Atau}
    A_\tau=i\mu\mathbb{I}_3+i
    \begin{pmatrix}
    0 & -\mu&  0 \\
    -\mu & 0 & -2\\
    0 & 2 & 0
    \end{pmatrix}.
\end{equation}
Splitting the matrix $A_\tau$ according to its diagonal and non-diagonal or traceless contributions, $A_\tau=A^{\rm d}_\tau+A^{\rm n-d}_\tau$, such that ${\rm Tr}[A^{\rm d}_\tau]=3i\mu$ and ${\rm Tr}[A^{\rm n-d}_\tau]=0$, one can readily observe the existence of a third-order exceptional point at $|\mu|=2$ where the three eigenstates and eigenvalues coalesce, i.e. $\left(A_\tau^{\rm n-d}\right)^3=0$~\cite{Uzdin2013}. Since we consider $\mu\leq 0$, we will investigate the distinct behavior at both sides of the critical value $\mu=-2$. 


\begin{figure}
    \centering
    \includegraphics[width=1\linewidth]{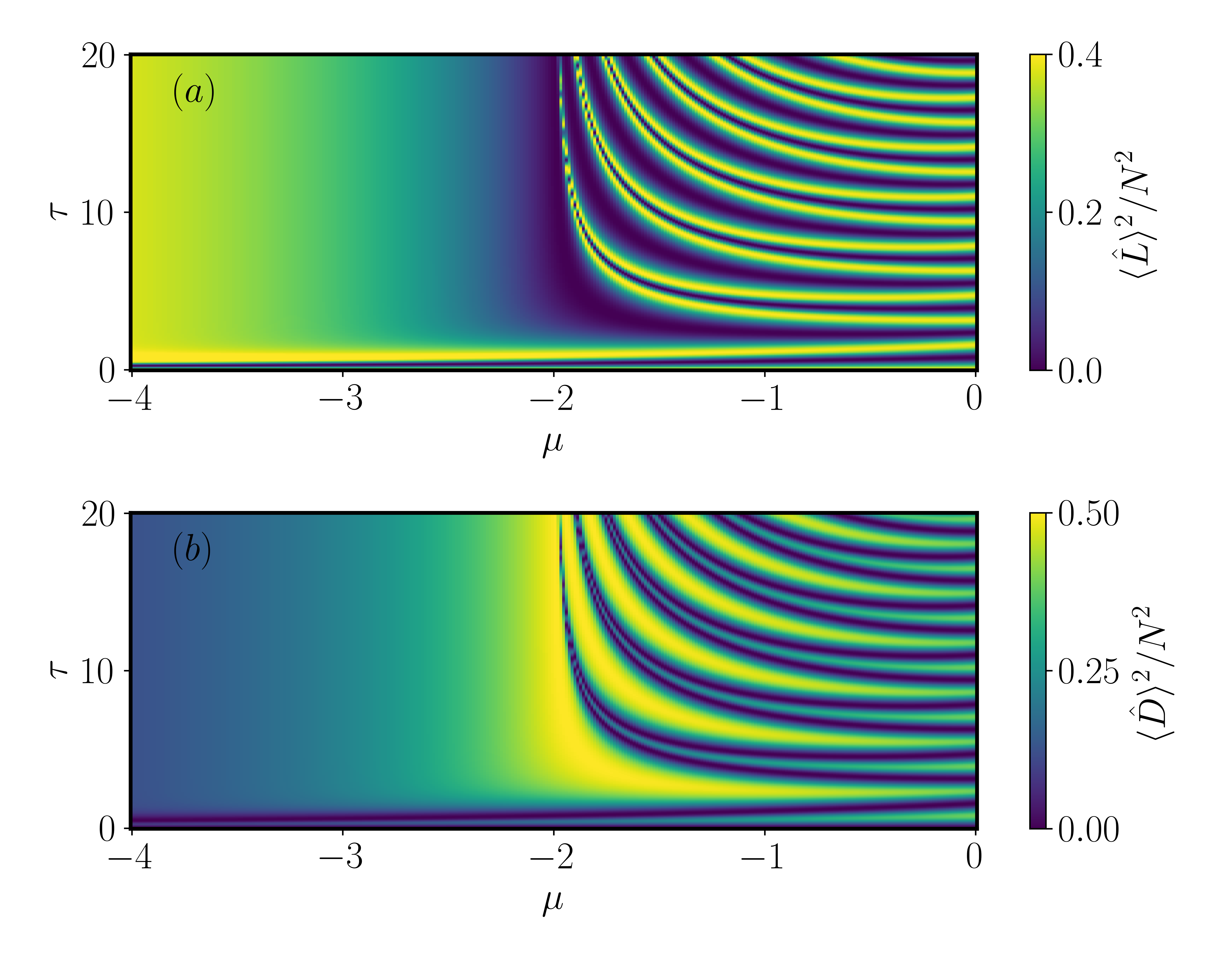}
    \caption{Dynamical signatures of the third-order EP. Panels (a) and (b) illustrate the ratio $\langle \hat{L}^2\rangle/N^2$ and  $\langle \hat{D}^2\rangle/N^2$, respectively, in a colormap as a function of the constant adiabatic parameter $\mu$ and the time $\tau$ (arbitrary units). The results correspond to an initial coherent state with $\alpha=2$ and $\omega_0=2$. The oscillatory dynamics ($-2<\mu\leq 0$) disappears for  $\mu<-2$ as  consequence of the third-order exceptional pointat $\mu=-2$.}
    \label{fig1}
\end{figure}

The signatures of the third-order exceptional point can be seen in the evolution of the expectation values $\langle \hat{H}(\tau)\rangle$, $\langle \hat{L}(\tau)\rangle$ and $\langle \hat{D}(\tau)\rangle$~\cite{Uzdin2013}. In the region $-2<\mu\leq 0$, these expectation values feature oscillatory dynamics. To the contrary, for $\mu<-2$ the oscillations are washed out and they instead display a monotonic exponential behavior. For convenience in subsequent developments, this sharp dynamical transition is illustrated in Fig.~\ref{fig1} for the normalized and squared expectation values $\langle \hat{L}(\tau)\rangle^2/N^2$ and $\langle \hat{D}(\tau)\rangle^2/N^2$, being $N^2=\langle \hat{H}(\tau)\rangle^2+\langle \hat{L}(\tau)\rangle^2+\langle \hat{D}(\tau)\rangle^2$. The results shown in Fig.~\ref{fig1} have been computed by an exact classical simulation of the dynamics under Eq.~\eqref{eq:dvdtau}, for an initial coherent state with amplitude $\alpha=2$ and setting $\omega_0=2$. Similar results can be found for different initial Gaussian states. Note that this fixes the initial expectation values according to $\langle \hat{H}(0)\rangle=\omega_0(|\alpha|^2+1/2)$,  $\langle \hat{L}(0)\rangle=-\omega_0|\alpha|^2\cos(2\phi)$, and $\langle \hat{D}(0)\rangle=\omega_0 |\alpha|^2\sin(2\phi)$, where $\alpha=|\alpha|e^{i\phi}$. It is worth mentioning that for the normalized expectation values, the region $\mu<-2$ is characterized by a rapid saturation to a constant value, while oscillatory dynamics are clearly visible for $-2<\mu\leq 0$.

A minimal quantum computer simulation of the third-order exceptional point follows by first encoding the expectation values $\langle \hat{H}(\tau)\rangle$, $\langle \hat{L}(\tau)\rangle$ and $\langle \hat{D}(\tau)\rangle$ into the amplitudes of a two-qubit wavefunction $\ket{\psi(\tau)}$, i.e. mapping the array $\vec{v}(\tau)$ into $\ket{\psi(\tau)}$ according to $\ket{\psi(\tau)}=\frac{1}{M}(\langle \hat{H}(\tau)\rangle \ket{00}+\langle \hat{L}(\tau)\rangle \ket{01}+\langle \hat{D}(\tau)\rangle \ket{10})$ with $M$ the normalization constant. The state $\ket{11}$ is not needed, and its population can be used as a proxy to verify a correct quantum computer implementation.

The time-independent Eq.~\eqref{eq:dvdtau} can be integrated according to $\mathcal{U}(\tau)=e^{-i\tau A_\tau}$ so that $\vec{v}(\tau)=\mathcal{U}(\tau)\vec{v}(0)$. For $\mu\neq \pm 2$, we find
\begin{align}\label{eq:Umu}
   &\mathcal{U}(\tau)=\nonumber\\&\frac{e^{\mu\tau}}{c_\mu}\begin{pmatrix}
       \frac{-4+\mu^2\cosh(c_\mu\tau)}{c_\mu} & -\mu\sinh(c_\mu\tau) & \frac{2\mu[\cosh(c_\mu\tau)-1]}{c_\mu} \\
       -\mu\sinh(c_\mu\tau) & c_\mu\cosh(c_\mu\tau) &  -2\sinh(c_\mu\tau) \\
       \frac{-2\mu[\cosh(c_\mu\tau)-1]}{c_\mu} & 2\sinh(c_\mu\tau) & \frac{\mu^2-4\cosh(c_\mu\tau)}{c_\mu}
   \end{pmatrix},
\end{align}
with $c_\mu=\sqrt{\mu^2-4}$. For $\mu=-2$, however, the operator $\mathcal{U}(\tau)$ adopts the form
\begin{align}\label{eq:U2}
    \mathcal{U}(\tau)=e^{-2\tau}\begin{pmatrix}1+2\tau^2 & 2\tau & -2\tau^2\\
        2\tau & 1 & -2\tau\\
        2\tau^2 & 2\tau & 1-2\tau^2
    \end{pmatrix}.
\end{align}
To make this operator suitable for the encoded two-qubit quantum state $\ket{\psi(\tau)}$, we extend it to $\tilde{\mathcal{U}}(\tau)=\mathcal{U}(\tau)+ia\ket{11}\bra{11}$ being $a\in\mathbb{R}$ an arbitrary constant. In this manner, $\mathcal{U}(\tau)$ in Eqs.~\eqref{eq:Umu}-\eqref{eq:U2} is written in the basis $\{\ket{00},\ket{01},\ket{10}\}$, and therefore $\tilde{\mathcal{U}}(\tau)$ simply rotates the irrelevant $\ket{11}$ state. However, the operator $\mathcal{U}(\tau)$ is not unitary as it stems from a non-Hermitian evolution. 
To make the time-evolution operator suitable for a quantum computer simulation, we rely on a unitary dilation employing an auxiliary qubit. This is possible as long as the linear operator $\tilde{\mathcal{U}}(\tau)$ embodies a contraction, $||\tilde{\mathcal{U}}(\tau)||\leq 1$ where $||\cdot||$ denotes the operator norm. One can verify that this condition is met iff $\mu\leq 0$ (see App.~\ref{app:contraction} for details). According to the Sz.-Nagy dilation theorem~\cite{SzNagy1953,Schaffer1955}, provided $||\tilde{\mathcal{U}}||\leq 1$ where $\tilde{\mathcal{U}}\equiv \tilde{\mathcal{U}}(\tau)$, we can write
\begin{align}\label{eq:Udilation}
    U(\tau)=\begin{pmatrix}
        \tilde{\mathcal{U}} & (\mathbb{I}_4-\tilde{\mathcal{U}}\tilde{\mathcal{U}}^\dagger)^{1/2}\\
        (\mathbb{I}_4-\tilde{\mathcal{U}}^\dagger\tilde{\mathcal{U}})^{1/2} & -\tilde{\mathcal{U}}^{\dagger}
    \end{pmatrix},
\end{align}
so that $U(\tau)U^\dagger(\tau)=U^\dagger(\tau) U(\tau)=\mathbb{I}_8$ is a valid unitary gate acting on three qubits. Applying this gate to an initial state $\ket{\Psi(0)}=\ket{\psi(0)}\ket{0}$ we obtain
\begin{align}\label{eq:Uaux}
U(\tau)\ket{\Psi(0)}=\tilde{\mathcal{U}}\ket{\psi(0)}\ket{0}+\sqrt{\mathbb{I}_4-\tilde{\mathcal{U}}^\dagger\tilde{\mathcal{U}}}\ket{\psi(0)}\ket{1}.
\end{align}
The desired solution $\ket{\psi(\tau)}=\mathcal{U}(\tau)\ket{\psi(0)}$ 
is obtained by post-selecting the $\ket{0}$ state on the auxiliary qubit. As result, the populations $p_{ij}$ of the two-qubit state that encode the solution, $p_{ij}=|\langle ij|\psi(\tau)\rangle|^2$ for $i,j\in\{0,1\}$ correspond to $p_{00}=\langle \hat{H}(\tau)\rangle^2/N^2$, $p_{01}=\langle \hat{L}(\tau)\rangle^2/N^2$, $p_{10}=\langle \hat{D}(\tau)\rangle^2/N^2$, and $p_{11}=0$ given that $\langle 11|\psi(0)\rangle=0$.

\begin{figure}
    \centering
    \includegraphics[width=1\linewidth]{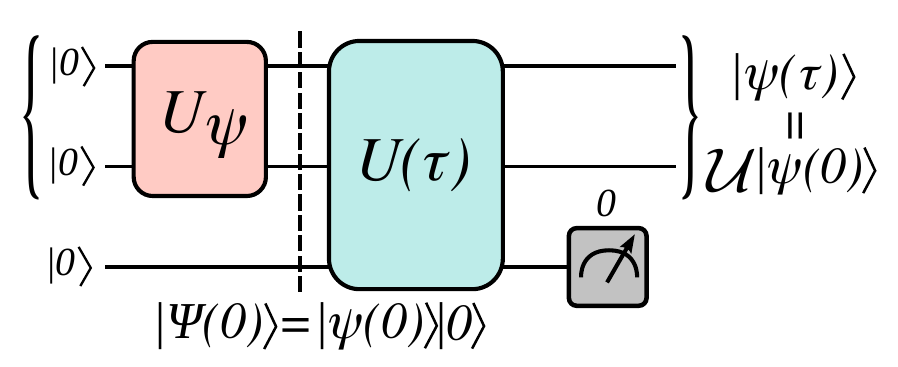}
    \caption{Quantum circuit representation for the simulation of the third-order exceptional point in a digital quantum computer. First, the initial state $\ket{\psi(0)}$ is prepared by $U_\psi$, i.e. $\ket{\psi(0)}=U_\psi\ket{00}$ and then subject to the unitary gate $U(\tau)$ acting on the three qubits. A post-selection of the auxiliary qubit on $\ket{0}$ leads to the desired solution in the two-qubit system, $\ket{\psi(\tau)}=\mathcal{U}\ket{\psi(0)}$.}
    \label{fig2}
\end{figure}

The quantum circuit representation is shown in Fig.~\ref{fig2}, where the top qubits are used to encode the state $\ket{\psi(\tau)}$, while the bottom one corresponds to the auxiliary qubit. Starting from $\ket{00}\ket{0}$, the initial state $\ket{\psi(0)}$ is prepared by a unitary gate $U_\psi$ such that $\ket{\psi(0)}=U_\psi\ket{00}$. In particular, for non-negative real initial coherent state amplitudes $\alpha\geq 0$, it follows that $U_\psi=\mathbb{I}_2\otimes {\rm R}_y(\theta)$ with $\theta=-2\arcsin[\alpha^2/\sqrt{(2\alpha^4+\alpha^2+1/4)}]$, being ${\rm R}_y(\theta)=e^{-i\theta \hat{\sigma}_y/2}$ a single-qubit rotation about the $y$-axis.  Hence, for an initial vacuum state, $\alpha=0$, it simply reduces to $U_\psi=\mathbb{I}_2\otimes \mathbb{I}_2$. The next step consists in the implementation of the unitary gate $U(\tau)$, according to Eq.~\eqref{eq:Udilation}. A post-selection of the outcome $0$ on the auxiliary qubit renders the two-qubit system in the state $\ket{\psi(\tau)}$, which can then be measured to retrieve the populations $p_{ij}$, and thus determine the expectation values $\langle \hat{H}(\tau)\rangle^2/N^2$, 
$\langle \hat{L}(\tau)\rangle^2/N^2$ and $\langle \hat{D}(\tau)\rangle^2/N^2$. 

For the quantum-computer simulation we use the IBM Quantum computer \verb|ibm_fez| v1.3.37~\cite{qiskit2024}. This quantum computer contains 156 available qubits. During the execution of the quantum circuits to generate the results (see App.~\ref{app:exp_details}), we selected the physical qubits $136$, $143$ and $144$. These were three neighboring qubits, with high quality, i.e. high single- and two-qubit gate fidelities, low readout and state preparation errors. In particular, the average single- and two-qubit gate error for this choice amounted to $0.016\%$ and $0.19\%$, respectively, while average readout error was $0.56\%$. 

\begin{figure}
    \centering
    \includegraphics[width=1\linewidth]{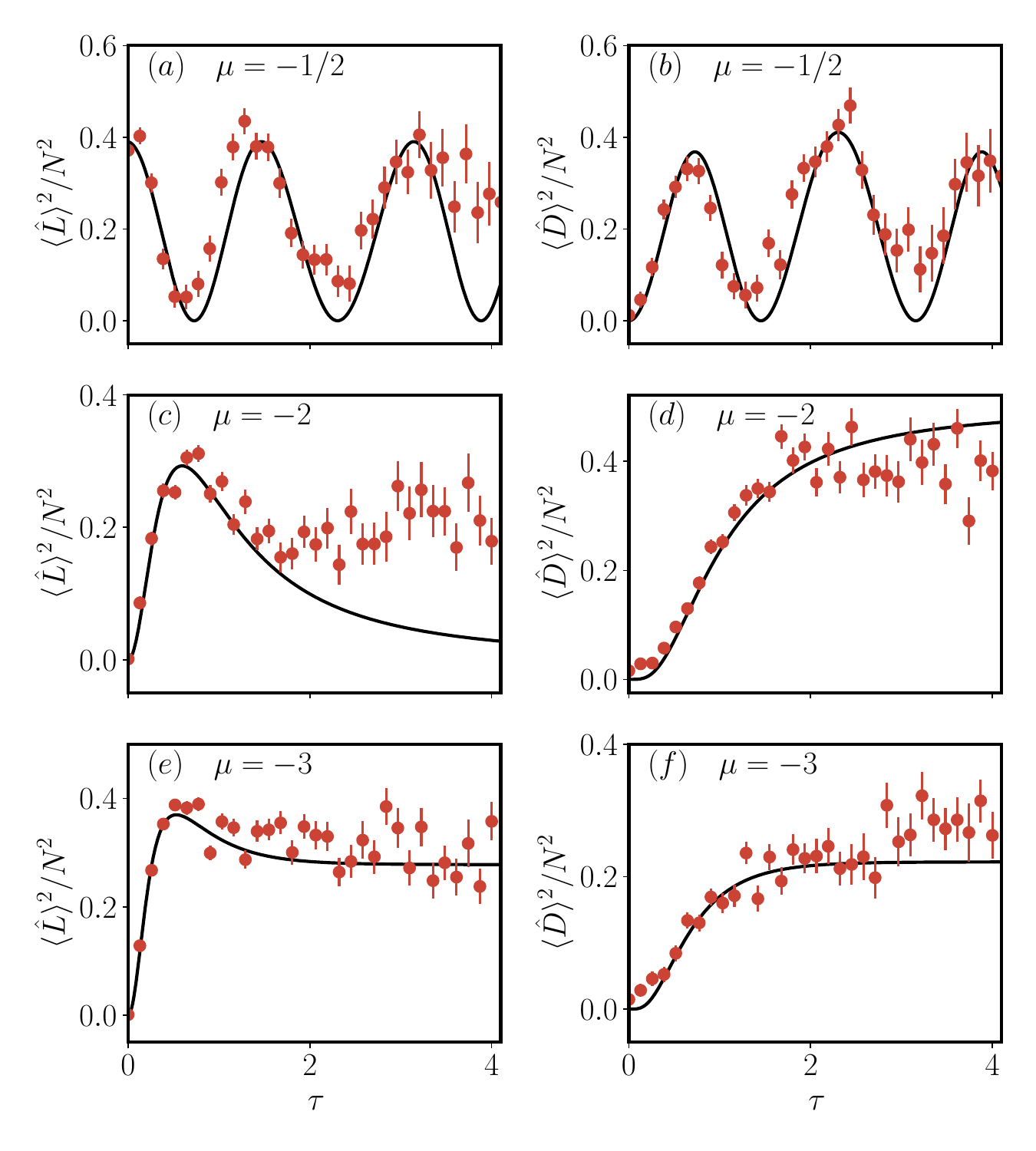}
    \caption{Signatures of the third-order exceptional point in a quantum computer simulation (points) together with the exact dynamics (solid lines) as a function of the rescaled time $\tau$ (arbitrary units). Top, middle and bottom panels correspond to $\mu=-1/2$, $-2$ and $-3$, respectively, while left and right panels to $\langle \hat{L}\rangle^2/N^2$ and $\langle \hat{D}\rangle^2/N^2$. The initial state for (a)-(b) is a coherent state with $\alpha=2$ to enlarge the amplitude oscillations, while a vacuum state for (c)-(f), $\alpha=0$. Errorbars represent the standard deviation for the considered shots, $N_m=2^{12}$ for (a) and (b), and $N_m=2^{14}$ for (c)-(f). See main text.}
    \label{fig3}
\end{figure}
\begin{figure}
    \centering
    \includegraphics[width=1\linewidth]{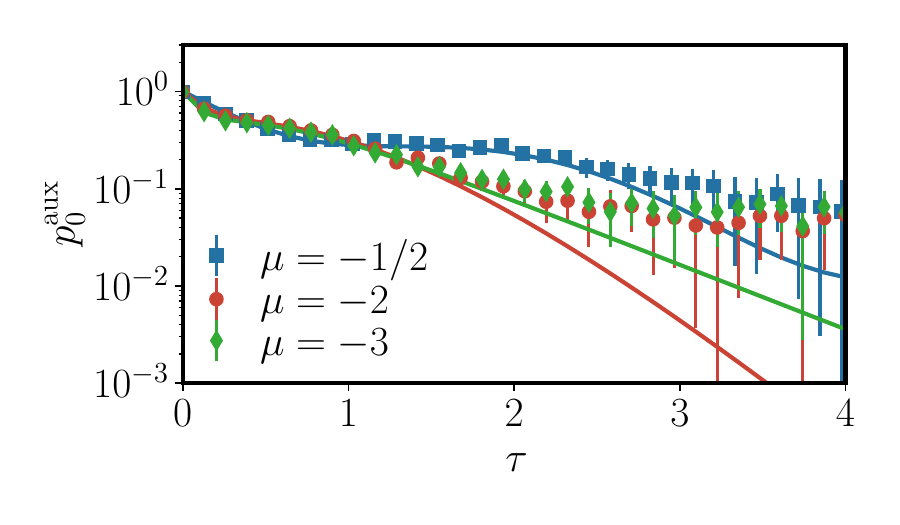}
    \caption{Probability of finding the auxiliary qubit in the state $\ket{0}$ after the implementation of the unitary gate $U(\tau)$, as a function of $\tau$ and for three values of $\mu$ considered in Fig.~\ref{fig3}, namely, $\mu=-1/2$, $-2$, $-3$, in blue, red and green colors. Solid lines correspond to the theoretical value $p_{0}^{\rm aux}=|\bra{0}U(\tau)\ket{\Psi(0)}|^2$. }
    \label{fig4}
\end{figure}

The quantum-computer simulation results obtained in \verb|ibm_fez| v1.3.37 are shown in Fig.~\ref{fig3} for three representative cases, namely, from top to bottom panels, $\mu=-1/2$, $-2$ and $-3$. Left and right panels correspond to $\langle\hat{L}\rangle^2/N^2$ and $\langle \hat{D}\rangle^2/N^2$, computed by measuring the populations $p_{01}$ and $p_{10}$ upon post-selection on the auxiliary qubit, respectively.  These results have been obtained performing an average over $N_m=2^{12}$ shots for $\mu=-1/2$, and $N_m=2^{14}$ for $\mu=-2$ and $-3$. In addition, we employ a standard measurement-error mitigation~\cite{Geller2020} (see App.~\ref{app:mem} for details). Although larger deviations are observed for increasing $\tau$,  the results agree with the theoretical behavior (solid line), revealing the presence of the third-order EP. These deviations stem from a decreasing probability to find the auxiliary qubit in state $\ket{0}$, $p_0^{\rm aux}=|\bra{0}U(\tau)\ket{\Psi(0)}|^2$ which vanishes in the  $\tau\to\infty$ limit, as $\mathcal{U}(\tau)$ contracts exponentially the norm of the state $\ket{\psi(0)}$ (see App.~\ref{app:contraction}). In Fig.~\ref{fig4} we compare the measured $p_{0}^{\rm aux}$ in the quantum-computer simulation with the theoretical expression, which can be obtained employing Eqs.~\eqref{eq:Umu}-\eqref{eq:U2}, resulting in $p_{0}^{\rm aux}=|\mathcal{U}\ket{\psi(0)}|^2$. The decrease in $p^{\rm aux}_0$ is more pronounced for $\mu=-2$, making it harder to correctly track the dynamics in this case during longer times $\tau$, as it can be observed in Fig.~\ref{fig3}(c)-(d). Importantly, this decrease reflects 
the contraction of the non-unitary evolution rather than an increased 
circuit complexity since the quantum circuit implementing $U(\tau)$ has 
fixed depth, independent of $\tau$, so this limitation carries no 
additional overhead. The visibility of the exceptional-point dynamics at large $\tau$ 
could be improved by state renormalization or by employing amplitude amplification techniques to boost the probability of the post-selected outcome without altering  the circuit structure~\cite{Brassard2002}. Nevertheless, the relevant dynamical transition is fully captured 
within the accessible range of $\tau$, where the sharp change between 
oscillatory and monotonic behavior at $\mu=-2$ is clearly resolved.

\subsection{Kibble-Zurek mechanism}\label{ss:KZ}

We now provide the first digital quantum demonstration of the Kibble-Zurek mechanism in a mean-field quantum phase transition with tunable critical exponent. The KZ mechanism connects out-of-equilibrium dynamics across a continuous phase transition to the equilibrium critical exponents that define the universality class~\cite{Kibble:76,Zurek:85,Zurek:96,Zurek:05,Dziarmaga:05,Damski:05,delCampo:14}. Its central prediction, the universal scaling of the density of defects (or residual energy) with the quench rate, has been verified in several analog platforms, but its realization in a digital setting with tunable non-linear ramps has not been achieved before this work.

Here we show the universal KZ scaling laws appearing in the considered mean-field quantum critical systems, whose effective low-energy description is governed by Eq.~\eqref{eq:Heff}, by means of a quantum computer simulation. Owing to their mean-field universality class, they are zero-dimensional systems. As a consequence, a universal KZ scaling law appears in the excitation energy when the quench finishes at the QPT~\cite{Hwang:15,Defenu:18,Puebla:20}. In particular, we consider non-linear drivings of the form~\cite{Barankov:08,Chandran:12,Garbe:22b,Jindal2026} 
\begin{align}\label{eq:gt}
    g(t)=g_f(1-(\tau_Q-t)^r/\tau_Q^r),
\end{align}
where an initial ground-state is brought from $g(t=0)=0$ to the final value $g_f$ in a time $\tau_Q$, i.e.  $g(t=\tau_Q)=g_f$. The adiabatic-impulse approximation is key to the KZ mechanism~\cite{Zurek:05}. This approximation relies on the separation of two time scales, the one due to the external driving $\Delta/\dot{\Delta}$, and the intrinsic system  time scale $1/\Delta$, being $\Delta$ the energy gap. If $\Delta/\dot{\Delta}\gg 1/\Delta$, the system has enough time to adiabatically follow the external change imposed by $g(t)$. However, this condition  unavoidably breaks down when approaching a QPT regardless of how slow the driving is performed,  given that $\Delta\to0$ when $g_f\to g_c=1$. This results in a transition from adiabatic to impulse dynamics at the so-called freeze-out instant when both time scales match. As a consequence, the properties of the system after being forced into the impulse regime are determined by those at the freeze-out instant $\tilde{g}$, and thus inherit the dependence on the equilibrium features of the QPT. Note that this excludes very rapid quenches $\tau_Q\ll 1/\omega_0$. In particular, under non-linear drivings as in Eq.~\eqref{eq:gt}, the freeze-out instant scales according to $1-\tilde{g}\sim \tau_Q^{-r/(z\nu r+1)}$~\cite{Barankov:08,deGrandi:10b,Chandran:12,Abah:22,Garbe:22b}. This scaling relation is central to the KZ mechanism. As we consider here, the excitation or residual energy of the system at the end of the quench, $E_R(\tau_Q)=\langle \hat{H}(\tau_Q)\rangle-E_{0}(g_f)$, being $E_0(g_f)=\omega_0\sqrt{1-g_f^2}/2$ the ground-state energy at $g_f$, displays a KZ scaling law as $E_R(\tau_Q)\sim \Delta(\tilde{g})\sim \tau_Q^{-\gamma_{\rm KZ}}$ where 
\begin{align}\label{eq:gammaKZ}
\gamma_{\rm KZ}=\frac{z\nu r}{z\nu r+1},
\end{align}
is the KZ exponent for the residual energy~\cite{Hwang:15,Defenu:18,Puebla:20}. Recall that here $z\nu=1/2$ for the considered mean-field critical systems. Although the KZ mechanism is often investigated under simple linear ramps ($r=1$), we extend here the quantum simulation to non-linear exponents $r>0$ as they lead to a non-trivial modification of the resulting KZ scaling law, Eq.~\eqref{eq:gammaKZ}. That is, the variation of KZ scaling laws as a function of the non-linear exponent $r$ can be deemed as a stringent and nontrivial test of non-equilibrium universality. 

We aim at observing the KZ scaling law of the residual energy via the quantum computer simulation using again the SU(1,1) algebra and the previously explained unitary dilation. However,  we must realize a time-dependent driving of our effective model, which in contrast to the investigation of the third-order EP, translates into a matrix $A(t)$ that explicitly depends on time. To avoid the large overhead of Trotterized time evolutions, we resort to a Wei-Norman expansion~\cite{Wei1963,Wei1964} to express the time-ordered evolution operator $\mathcal{U}(\tau_Q)$ in compact form. Following this approach (we refer to App.~\ref{app:WN} for details), we can write $\mathcal{U}(\tau_Q)$ as a product of four terms, i.e.
\begin{align}\label{eq:UWN}
    \mathcal{U}(\tau_Q)=e^{\xi \mathbb{I}}e^{z \lambda_7}e^{y\lambda_4}e^{x\lambda_1},
\end{align}
where $\lambda_{1,4,7}$ denote the Gell-Mann matrices of $\mathit{SU}(3)$ that form a $\mathit{SU}(2)$ subset, $[\lambda_7,\lambda_1]=i\lambda_4$, $[\lambda_1,\lambda_4]=i\lambda_7$ and $[\lambda_4,\lambda_7]=i\lambda_1$. The coefficients $\xi,x,y$ and $z$ carry the dependence on the quench time $\tau_Q$ as well as on the functional form of $g(t)$, which can be computed for $g_f<g_c=1$, but arbitrarily close to $g_c=1$ to observe KZ scaling laws.  Moreover, the coefficients $\xi,x,y$ are real, $\xi,x,y\in\mathbb{R}$, while ${\rm Re}[z]=0$ so $z$ is a purely imaginary number. Clearly, $\mathcal{U}(\tau_Q)$ is not unitary. Moreover, one can verify that $\mathcal{U}(\tau_Q)$ is a contraction (see details in App.~\ref{app:WNcontraction}). Notice also that, while $\tau_Q$ refers to the physical quench time spent in bringing the system from $g=0$ to $g_f$, in the quantum computer simulation $\tau_Q$ appears as a parameter that simply modifies the values of the coefficients, $\xi,x,y$ and $z$. That is, the quantum circuit complexity is independent of the chosen value for $\tau_Q$.

\begin{figure}
    \centering
    \includegraphics[width=\linewidth]{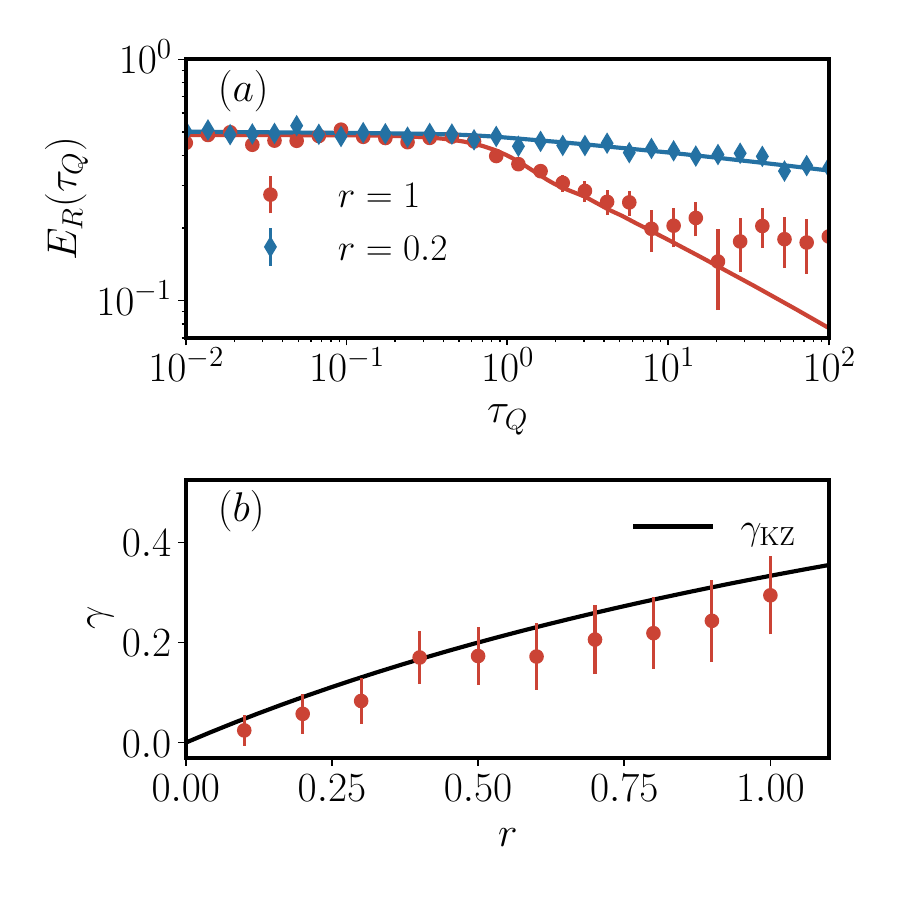}
    \caption{(a) Residual energy $E_R(\tau_Q)$ for a linear (red, $r=1$) and non-linear ramp (blue, $r=0.2$) as a function of the quench time $\tau_Q$ ending close to the critical point $1-g_f=10^{-4}$, in log-log scale. The results of the quantum computer simulation are shown with points, while solid lines correspond to the theoretical value.  For fast quenches $\tau_Q\ll 1$, the residual energy saturates, while it exhibits a KZ scaling for $\tau_Q\gtrsim 1$. (b) Fitted exponent from the quantum computer simulation $E_R(\tau_Q)\propto \tau_Q^{-\gamma}$ for different non-linear ramps $r$ in the interval $\tau_Q\in[2,8]$. The results are compared with the predicted KZ exponent $\gamma_{\rm KZ}=z\nu r/(z\nu r+1)$ with $z\nu=1/2$. See main text for further details. }
    \label{fig5}
\end{figure}


We proceed as before by using an auxiliary qubit to perform the unitary dilation, i.e. using Eq.~\eqref{eq:Udilation} but with the appropriate evolution operator $\mathcal{U}(\tau_Q)$ in Eq.~\eqref{eq:UWN}. Hence,  we are now in the position to realize the quantum computer simulation of the unitary gate $U(\tau_Q)$, as shown in Fig.~\ref{fig2}. Choosing again $\omega_0=2$, and starting from the ground state at $g(t=0)=0$, our initial state reads as $\ket{\Psi(0)}=\ket{\psi(0)}\ket{0}=\ket{00}\ket{0}$ so that $U_\psi=\mathbb{I}_2\otimes \mathbb{I}_2$. After the implementation of the quantum circuit, the population of the state $\ket{00}\ket{0}$ gives the squared energy of the evolved state at time $\tau_Q$,
\begin{align}
    p_{000}=|\langle 000|U(\tau_Q)\ket{\Psi(0)}|^2=\langle \hat{H}(\tau_Q)\rangle^2.
\end{align}
We then compute the residual energy $E_R(\tau_Q)$  by subtracting the ground-energy contribution $E_0(g_f)=\frac{\omega_0}{2}\sqrt{1-g_f^2}$  to $\sqrt{p_{000}}$, i.e. $E_R(\tau_Q)=\sqrt{p_{000}}-\omega_0\sqrt{1-g_f^2}/2$.  Note that for $g_f\approx g_c=1$, it follows $E_0(g_f)\approx 0$ so that one obtains directly $E_R(\tau_Q)\approx \sqrt{p_{000}}$. This quantity is then expected to display a universal KZ scaling law, $E_R(\tau_Q)\sim \tau_Q^{-\gamma_{\rm KZ}}$, with $\gamma_{\rm KZ}$ in Eq.~\eqref{eq:gammaKZ}, when the ramp finishes close to the critical point $g_f\approx g_c$ and for $\tau_Q\gtrsim 1/\omega_0$. 

The results of the quantum computer simulation  employing \verb|ibm_fez| v.1.3.37 are shown in Fig.~\ref{fig5}(a) as a function of the quench time $\tau_Q$, together with the theoretical values (solid line). The results correspond to a linear ($r=1$) and non-linear ramp ($r=0.2$), both ending at  $1-g_f=10^{-4}$, which is sufficiently close to the QPT to observe the emerging KZ scaling. Each point corresponds to $\sqrt{p_{000}}$, averaged over $N_m=2^{12}$ shots after a standard measurement-error mitigation (see App.~\ref{app:mem}). In Fig.~\ref{fig5}(a) one can observe the transition from sudden-quench dynamics ($\tau_Q\lesssim 1/\omega_0$) where the residual energy saturates, to the KZ scaling region ($\tau_Q\gtrsim 1/\omega_0$) where $E_R(\tau_Q)\sim \tau_Q^{-\gamma_{\rm KZ}}$, i.e. $E_R(\tau_Q)$ decreasing with the quench time following the KZ universal power law. The results of the quantum computer simulation deviate from the theoretical values when $E_R(\tau_Q)$ becomes  comparable to circuit and readout errors. In our case, the three-qubit register suffers a readout error that can be estimated as $3\times e_m\approx 1.7\cdot 10^{-2}$, being $e_m=0.56\%$ the average qubit readout error. Given that $E_R(\tau_Q)\approx \sqrt{p_{000}}$, the quantum computer simulation will not be able to follow the theoretical scaling law when the residual energy falls below this value, i.e. $E_R(\tau_Q)\lesssim \sqrt{3e_m}\approx 1.3\cdot 10^{-1}$. This sets a limit  for the observation of the scaling law  at long quench times and for larger scaling exponents. For $r=1$, this takes place already for $\tau_Q\gtrsim 10^1$, above which the quantum computer results deviate from the theoretical curve (cf. Fig.~\ref{fig5}(a)).  However, smaller non-linear exponents allow to verify the KZ mechanism via this quantum computer simulation during longer quench times since $E_R(\tau_Q)$ decays slower with $\tau_Q$, as shown in  Fig.~\ref{fig5}(a) for $r=0.2$. 


In order to further corroborate the KZ mechanism for the residual energy, we compute $E_R(\tau_Q)$ for different values of $r$ and then fit the measured residual energy to $E_R(\tau_Q)\propto \tau_Q^{-\gamma}$. The fitted scaling exponents $\gamma$ are shown in Fig.~\ref{fig5}(b) as a function of $r$, together with the KZ predicted exponent $\gamma_{\rm KZ}=z\nu r/(z\nu r+1)=r/(r+2)$ since $z\nu=1/2$ (cf. Eq.~\eqref{eq:gammaKZ}). For each $r$ value, a fit has been performed to $10$ data points in the interval $\tau_Q\in[2,8]$ to avoid the plateau due to readout and accumulated circuit errors. The good agreement between the theoretical KZ scaling  $\gamma_{\rm KZ}$ and the observed exponent $\gamma$ verifies the universal scaling law dictated by KZ mechanism. 
These results constitute the first digital quantum demonstration of controllable KZ scaling in a mean-field QPT with tunable non-linear exponents $r$, providing an independent and nontrivial verification of the universal scaling law.

\section{Conclusions}\label{s:conc}

We have presented a compact and efficient framework for simulating 
the out-of-equilibrium dynamics of mean-field critical systems on a 
digital quantum computer. By exploiting the SU(1,1) algebraic 
structure of the effective low-energy Hamiltonian, we encoded the 
relevant dynamics into a two-qubit system subject to a non-Hermitian 
evolution, and employed a unitary dilation with a single auxiliary 
qubit to render the simulation compatible with standard gate-based 
hardware. The resulting circuit 
depth is independent of the simulated evolution time, circumventing 
the overhead typically associated with Trotterized implementations.

We demonstrate the power of this framework by investigating two 
distinct and paradigmatic critical phenomena. First, we probed the 
sharp dynamical transition induced by a third-order exceptional point 
in the non-Hermitian evolution arising from a constant adiabatic 
parameter modulation. The quantum computer results obtained on 
\texttt{ibm\_fez} v1.3.37 clearly resolve the transition between 
oscillatory and monotonic dynamics at the critical value $\mu = -2$, 
in good agreement with the exact theoretical predictions. Second, we 
verify the universal KZ scaling law for the residual 
energy in a mean-field quantum phase transition~\cite{Puebla:20,Abah:22}, extending the analysis to non-linear ramps with varying 
exponent $r$. The fitted KZ exponents $\gamma$ are in good
agreement with the predicted $\gamma_\mathrm{KZ} = z\nu r/(z\nu r + 
1)$ with $z\nu = 1/2$, constituting the first digital quantum 
demonstration of controllable KZ scaling in a mean-field quantum 
phase transition.

The main limitation of the current implementation is the decay of 
the post-selection probability $p_0^\mathrm{aux}$ at long evolution 
times, which reflects the contraction of the non-unitary dynamics 
rather than an increased circuit complexity. This limitation could be 
mitigated in future implementations through stare renormalization
or amplitude amplification techniques, without altering the circuit 
structure. Furthermore, the readout errors of the three-qubit 
register set a practical floor for the residual energy that can be 
reliably resolved, restricting the accessible range of quench times 
for larger KZ exponents.

The presented algebraic encoding provides a 
scalable route toward the simulation of larger critical 
systems, as the circuit complexity does not grow with the system size 
within the mean-field description. The framework is directly 
applicable to other models sharing the same universality class, and 
could be extended to explore further non-equilibrium phenomena such 
as anti-Kibble--Zurek behavior~\cite{Puebla:20}, dynamical quantum 
phase transitions~\cite{Puebla:20b}, or critical metrology protocols~\cite{Garbe:20,Garbe:22b,Garbe:22,DiCandia:23,Mihailescu:26}. 
As quantum hardware continues to improve in gate fidelity and qubit 
connectivity, the approach demonstrated here will enable increasingly 
precise and controlled studies of non-Hermitian criticality on 
digital quantum processors.

\begin{acknowledgments}

We acknowledge financial support through the DIREQT research project CJU-010200-2026-3  (Next Generation EU), EQA under project ID 101298535 (EU-Digital), and from the Spanish Government via the project PID2021-126694NA-C22 (MCIU/AEI/FEDER, EU) and project TSI-069100-2023-8 (Perte Chip-NextGenerationEU). RP and ET also acknowledge the Ram{\'o}n y Cajal (RYC2023-044095-I) and (RYC2020-030060-I) research fellowships. FJGR thanks the Spanish Supercomputing Network (Red Espa\~nola de Supercomputaci\'on, RES) for providing computational resources under project FI-2026-1-0056. We further acknowledge the use of IBM Quantum services for this work. The views expressed are those of the authors, and do not reflect the official policy or position of IBM or the IBM Quantum team.  Data and numerical codes are available upon request from the authors. 
\end{acknowledgments}

\appendix

\section{Effective description of mean-field critical systems}\label{app:longrange2qho}

In this appendix we provide a brief derivation of the equivalent effective low-energy description of the LMG and QR model in the limit where they become critical.

The LMG model, with Hamiltonian $\hat{H}_{\rm LMG}$~\eqref{eq:HLMG}, written in terms of the collective $N$-spin operators, $\hat{J}_{x,y,z}$, displays a QPT at $g_c=1$ in the thermodynamic limit $N\to\infty$~\cite{Dusuel:04,Dusuel:05}. In the region $0\leq g\leq g_c=1$ and for the subspace of maximum spin $J=N/2$, the effective low-energy can be derived using the Holstein-Primakoff transformation, i.e. $\hat{J}_z=J-\hat{a}^\dagger \hat{a}$, $\hat{J}_+=2J\sqrt{1-\hat{a}^\dagger \hat{a}/(2J)}\hat{a}$, $\hat{J}_-=2J\hat{a}^\dagger \sqrt{1-\hat{a}^\dagger \hat{a}/(2J)}$ with $\hat{J}_x=(\hat{J}_++\hat{J}_-)/2$. In the $N\to\infty$ limit, $\hat{J}_+=2J\hat{a}$, $\hat{J}_-=2J\hat{a}^\dagger$, and substituting these operators in $\hat{H}_{\rm LMG}$ we find $\hat{H}_{\rm LMG}=\omega_0 \hat{a}^\dagger \hat{a}-g^2\omega_0(\hat{a}+\hat{a}^\dagger)^2/4$ up to constant energy shifts. This Hamiltonian corresponds to $\hat{H}$ in Eq.~\eqref{eq:Heff}. 

The QR model $\hat{H}_{\rm QR}$~\eqref{eq:HQR} displays a QPT at $g_c=1$, with $g\equiv 2\lambda/\sqrt{\Omega\omega_0}$, but in the parameter limit $\eta\to\infty$, being $\eta\equiv \Omega/\omega_0$~\cite{Hwang:15}. The low-energy description for the phase $0\leq g\leq g_c=1$ follows by a Schrieffer-Wolff transformation $\hat{U}_{SW}^\dagger \hat{H}_{\rm QR} \hat{U}_{SW}$ with $\hat{U}_{SW}=e^{\hat{S}}$ and $\hat{S}=\frac{i\lambda}{\Omega}(\hat{a} + \hat{a}^\dagger)\hat{\sigma}_y$ and a projection onto the low-energy spin state. Taking the $\eta\to\infty$ limit, and discarding constant energy terms, the resulting Hamiltonian corresponds to $\hat{H}$ given in Eq.~\eqref{eq:Heff}.

\section{Conditions for a contractive map}\label{app:contraction}

In this appendix, we provide details to show that time-evolution operator for the third-order exceptional point $\mathcal{U}(\tau) = e^{-i \tau A_\tau}$ is a contraction (i.e. its operator norm satisfies $||\mathcal{U}(\tau)|| \leq 1$) for all $\tau \ge 0$ iff $\mu \le 0$. Note that since $\tilde{\mathcal{U}}(\tau)$ is extended to perform an arbitrary rotation on the state $\ket{11}$, it is enough to focus on   $\mathcal{U}(\tau)$. The matrix $A_\tau$ in Eq.~\eqref{eq:Atau} is defined as $A_\tau = i\mu \mathbb{I}_3 + i M$ where
\begin{align}
M = \begin{pmatrix} 0 & -\mu & 0 \\ -\mu & 0 & -2 \\ 0 & 2 & 0 \end{pmatrix},
\end{align}
with parameter $\mu \in \mathbb{R}$ and time $\tau \ge 0$. Since $i\mu \mathbb{I}_3$ commutes with $iM$, it follows $\mathcal{U}(\tau)=e^{-i\tau A_\tau}=e^{\mu \tau}e^{\tau M}$, 
which implies that $||\mathcal{U}(\tau)|| = e^{\mu \tau} ||e^{\tau M}||$. 

To compute $\|e^{\tau M}\|$ we note that $M$ satisfies the pseudo-antisymmetry property $K M K = -M^T$ for $K = \rm{diag}(-1, 1, 1)$. Consequently, the matrix $W(\tau) = (e^{\tau M})^T e^{\tau M}$ obeys $W^{-1} = K W K$, dictating that its eigenvalues take the reciprocal-symmetric form $\{\lambda, \lambda^{-1}, 1\}$ with $\lambda>0$. The maximum singular value of $e^{\tau M}$ is then $\sigma_{\max}(e^{\tau M}) = \sqrt{\lambda} = \nu + \sqrt{\nu^2 - 1}$, where $\nu \ge 1$ and take the following form depending on $\mu$,
\begin{align}\label{eq:nucases}
\nu = \begin{cases}
1 + \frac{\mu^2}{4 - \mu^2} \left[1 - \cos\left(\sqrt{4-\mu^2}\,\tau\right)\right], & \mu^2 < 4, \\
1 + 2\tau^2, & \mu^2 = 4, \\
1 + \frac{\mu^2}{\mu^2 - 4} \left[\cosh\left(\sqrt{\mu^2-4}\,\tau\right) - 1\right], & \mu^2 > 4.
\end{cases}
\end{align}
After some algebra one can show that the contraction condition $||\mathcal{U}(\tau)|| = e^{\mu \tau} \left( \nu + \sqrt{\nu^2 - 1} \right) \le 1$ is equivalent to
\begin{align}\label{eq:nucond}
\nu \le \cosh(\mu \tau).
\end{align}
Therefore, one can already see that $\mu\leq 0$ is required: if $\mu>0$, then $e^{\mu \tau} (\nu + \sqrt{\nu^2 - 1}) > 1, \forall \tau>0$ thus failing to be a contraction. A further inspection reveals that the condition in Eq.~\eqref{eq:nucond} holds for all $\nu$ cases (cf. \eqref{eq:nucases}) provided $\mu\leq 0$, thus $||\mathcal{U}(\tau)||\leq 1$  iff $\mu\leq 0$, as stated in the main text. 

\section{Further details of IBM quantum experiments}\label{app:exp_details}

As commented in the main text, all the experiments were carried out using \verb|ibm_fez| v1.3.37, employing the three physical qubits 136, 143 and 144. The calibration for measurement-error mitigation was performed twice: \verb|2026-08-04T12:52:32Z| and \verb|2026-09-02T10:09:22Z| (date and finish time in standard UTC format). The simulations for the third-order exceptional point were performed on \verb|2026-08-04T15:14:40Z|, \verb|2026-08-04T15:55:54Z| and \verb|2026-08-04T15:58:18Z|, for $\mu=-1/2$, $-2$ and $-3$, respectively, corresponding to the data plotted in Figs.~\ref{fig3} and~\ref{fig4}. The results shown in Fig.~\ref{fig5}(a) were run on \verb|2026-08-04T16:47:40Z|, and \verb|2026-08-04T16:49:39Z|, for $r=0.2$ and $r=1$, respectively.  The quantum simulations for the fitted exponent $\gamma$ in Fig.~\ref{fig5}(b) were executed on \verb|2026-09-02| at (UTC) times \verb|11:55:25|, \verb|11:40:44|, \verb|11:43:29|, \verb|11:43:44|, \verb|11:56:17|, \verb|11:43:56|, \verb|11:44:08|, \verb|12:01:49|, \verb|12:20:17|, \verb|11:41:15| for $r=0.1$, $0.2,\dots,1.0$, respectively. The results plotted in Figs.~\ref{fig3}-\ref{fig5}(a) were post-processed using the first calibration obtained on \verb|2026-08-04|, while those in Fig.~\ref{fig5}(b) using the second calibration performed on \verb|2026-09-02|.

\section{Measurement error mitigation}\label{app:mem}
As commented in the main text, we employ a standard technique for mitigating the measurement assignment error~\cite{Geller2020,Nation2021}. The raw counts from the quantum experiment provides a probability distribution $\vec{p}_{\rm noisy}$ over all possible outcomes, which deviates from the ideal distribution $\vec{p}_{\rm ideal}$. These distributions are related by the error assignment matrix $E$, such that
\begin{align}
    \vec{p}_{\rm noisy}=E\vec{p}_{\rm ideal}.
\end{align}
In this manner, the matrix elements $E_{i,j}$ correspond to reading the state $\ket{i}$ when the system in the state $\ket{j}$.  Since $E$ is estimated from a finite sample, its inverse $E^{-1}$ may be ill defined. 
A bounded-minimization approach is typically employed~\cite{Geller2020}, such that a measurement-error mitigated distribution $\vec{p}_{\rm mem}$ follows from $\min_{\vec{p}_{\rm mem}}|| E\vec{p}_{\rm mem}-\vec{p}_{\rm noisy}||^2_2$ constrained to $\sum_i p_{{\rm mem},i}=1$ with $p_{{\rm mem},i}\geq 0$, and where $||\vec{p}||_2^2=\sum_i p_i^2$.  In this work, we use this strategy. Note that the calibration of $E$ is feasible in our case given that our quantum circuits involve three qubits, enabling to keep track of correlated measurement errors. 

To mitigate readout errors we first run a calibration stage to estimate $E$. We prepare the $N=3$ qubits in each of the possible $2^3=8$ states $\ket{j}$, with $j\in\{0,1\}^3$, and then measure them. For each state, this is repeated $N_m=2^{12}$ times, which leads to the $j$th column of $E$, i.e. $E_{i,j}$, so that by construction $\sum_{i}E_{i,j}=1$. Then, the measurement-error mitigated probability distribution $\vec{p}_{\rm mem}$ follows from the constrained minimization explained before,  which is done using a standard Sequential Least Squares Programming (SLSQP) algorithm. 

\section{Wei-Norman expansion}\label{app:WN}
As commented in the main text, the time-evolution propagator for the ramp-like protocol required to explore the KZ mechanism can be expressed in a compact form making use of the Wei-Norman expansion~\cite{Wei1963,Wei1964}. The three-component vector $\vec{v}(t)=(\langle H\rangle, \langle L\rangle, \langle D\rangle)^T$ obeys the differential equation
\begin{align}
    \frac{d}{dt}\vec{v}(t)=B(t)\vec{v}(t),
\end{align}
where $B(t)=-iA(t)=\omega(t)\mu(t)\mathbb{I}-\omega(t)\mu(t)\lambda_1-i2\omega(t)\lambda_7$, being $\lambda_j$ the Gell-Mann matrices of $\mathit{SU}(3)$ (cf. Eq.~\eqref{eq:Amatrix}). In particular, given that $[\lambda_7,\lambda_1]=i\lambda_4$, $[\lambda_1,\lambda_4]=i\lambda_7$ and $[\lambda_4,\lambda_7]=i\lambda_1$, the matrices $\lambda_{1,4,7}$  form a closed algebra, i.e. a subset $\mathit{SU}(2)$ within $\mathit{SU}(3)$. In this manner, one can write a general expression for the time propagator as a product of exponentials~\cite{Wei1963,Wei1964},
\begin{align}
\mathcal{U}(t)=e^{\xi(t)\mathbb{I}}e^{z(t)\lambda_7}e^{y(t)\lambda_4}e^{x(t)\lambda_1},
\end{align}
dependent on the coefficients $\xi(t),x(t),y(t)$ and $z(t)$, whose values are determined upon imposing
\begin{align}
    \frac{d}{dt}\mathcal{U}(t)=B(t)\mathcal{U}(t), 
\end{align}
that is, 
\begin{align}
    \dot{\xi}(t)\mathbb{I}&+\dot{z}(t)\lambda_7+\dot{y}(t)e^{z(t)\lambda_7}\lambda_4e^{-z(t)\lambda_7}+\nonumber\\&+\dot{x}(t)e^{z(t) \lambda_7}e^{y(t)\lambda_4}\lambda_1 e^{-y(t)\lambda_4}e^{-z(t)\lambda_7}=B(t).
\end{align}
This already sets the condition  $\xi(t)=\int_0^t dt' \omega(t')\mu(t')\in\mathbb{R}$, while the rest of the coefficients obey a set of coupled non-linear differential equations,
\begin{align}
    \dot{z}(t)&-i\dot{x}(t)\sinh(y(t))=-2i \omega(t) \nonumber \\
    \dot{y}(t)&\cosh(z(t))+i\dot{x}(t)\cosh(y(t))\sinh(z(t))=0 \nonumber \\
    \dot{x}(t)&\cosh(y(t))\cosh(z(t))-i\dot{y}(t)\sinh(z(t))=-\omega(t)\mu(t),\nonumber
\end{align}
with the initial condition $x(0)=y(0)=z(0)=0$, and also $\xi(0)=0$, given that $\mathcal{U}(0)=\mathbb{I}_3$. These equations can be manipulated to isolate the terms $\dot{x}(t)$, $\dot{y}(t)$ and $\dot{z}(t)$, which result in
\begin{align}
    \label{eq:xdot}
    \dot{x}(t)&=\frac{-\omega(t)\mu(t)}{\cosh(y(t)){\rm sech}(z(t))},\\
    \label{eq:ydot}
    \dot{y(t)}&=i\omega(t)\mu(t)\sinh(z(t)),\\ \label{eq:zdot}
    \dot{z}(t)&=-i\omega(t)\left[2+\mu(t)\cosh(z(t))\tanh(y(t))\right].
\end{align}

\begin{figure}
    \centering
    \includegraphics[width=\linewidth]{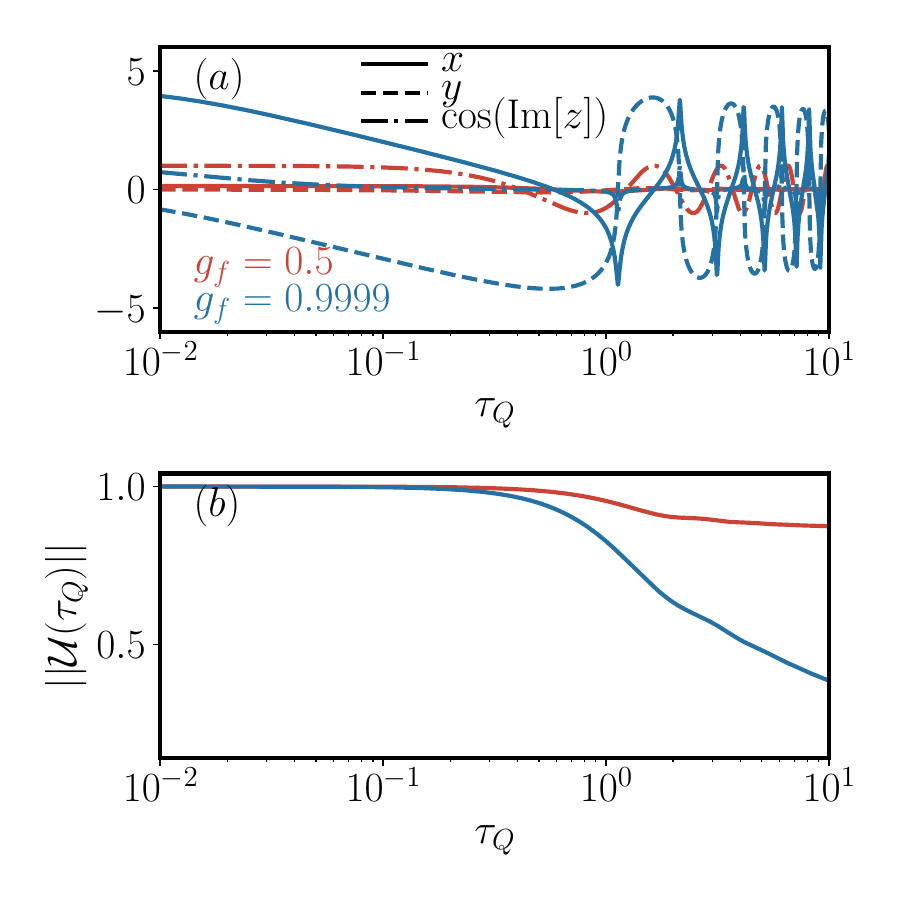}
    \caption{(a) Coefficients that determine the evolution operator $\mathcal{U}(\tau_Q)$ under a linear ramp $g(t)=g_f t/\tau_Q$ as a function of $\tau_Q$, ending at $g_f=1/2$ (red) and close to the QPT $1-g_f=10^{-4}$ (blue). The solid, dashed and dotted-dashed lines correspond to $x$, $y$ and $\cos({\rm Im}[z])$, respectively. The coefficient $\xi$ is constant and amounts to $\log(1-g_f^2)/2$ (see main text). (b) Norm of the evolution operator $||\mathcal{U}(\tau_Q)||$ for the two cases shown in (a), clearly showing $||\mathcal{U}(\tau_Q)||\leq 1$.}
    \label{fig6}
\end{figure}

Upon integration, these parameters, together with $\xi(\tau_Q)$, completely determine $\mathcal{U}(\tau_Q)$. Note that Eqs.~\eqref{eq:xdot}-\eqref{eq:zdot} imply that $x(t),y(t)\in\mathbb{R}$ while $z(t)$ is a purely imaginary number, ${\rm Re}[z(t)]=0\ \forall t$. Under a ramp $g(t)$, so that $\omega(t)=\omega_0\sqrt{1-g^2(t)}$, the solution for  $\xi(\tau_Q)$ follows from 
\begin{align}
    \xi(\tau_Q)=\int_0^{\tau_Q} dt\omega(t)\mu(t)=\int_0^{\tau_Q} dt \frac{\dot{g}(t)g(t)}{g^2(t)-1}.
\end{align}
For a linear ramp, $g(t)=g_f t/\tau_Q$ with $t\in[0,\tau_Q]$, it results in $\xi(\tau_Q)=\frac{1}{2}\log(1-g_f^2)$. This already shows the a singular behavior when the ramp ends exactly at the critical point $g_f=g_c=1$. For other parameters, there is no closed expression, so the solution is obtained by numerical integration under the desired time-dependent protocol $\omega(t)$. In this manner, the dependence on the quench time $\tau_Q$ only affects the gate parameters $x(\tau_Q),y(\tau_Q),z(\tau_Q)$ and $\xi(\tau_Q)$, which completely determine the operator $\mathcal{U}(\tau_Q)$ that is then implemented in the quantum computer simulation. Thus, the actual protocol time in the quantum computer execution, as well as the number of gates or steps remains unaltered regardless of the simulated quench time $\tau_Q$. The implemented coefficients $x(\tau_Q), y(\tau_Q), z(\tau_Q)$ for a linear ramp ($r=1$) are shown in Fig.~\ref{fig6} as a function of $\tau_Q$. The coefficient $\xi(\tau_Q)$ is not shown as it is constant and equals $\xi(\tau_Q)=\frac{1}{2}\log(1-g_f^2)$. While for a ramp ending far from the critical point, e.g $g_f=1/2$, the parameters vary smoothly with $\tau_Q$, these coefficients exhibit non-trivial oscillations reflecting the onset of critical dynamics when $g_f$ approaches $g_c=1$ (cf. Fig.~\ref{fig6}). Similar results can be obtained for non-linear ramps $g(t)=g_f(1-(\tau_Q-t)^r/\tau_Q^r)$ with $r>0$.  

\subsection{Contraction}\label{app:WNcontraction}

The unitary dilation in Eq.~\eqref{eq:Udilation} can be performed as long as $\mathcal{U}(\tau_Q)$ is a contraction.  Upon the Wei-Norman expansion, cf. Eq.~\eqref{eq:UWN}, with ${\rm Re}[z]=0$, it follows that the operator norm $||\mathcal{U}(\tau_Q)||=e^{\xi}||e^{y \lambda_4}e^{x\lambda_1}||$ given that $e^{z\lambda_7}$ is unitary. By explicitly computing the exponentials, a simple calculation leads to $||\mathcal{U}(\tau_Q)||=e^\xi e^{\beta}$ with $\beta={\rm acosh}[\cosh(x)\cosh(y)]$. Hence, $\mathcal{U}(\tau_Q)$ is a contraction if $\xi+\beta\leq 0$, or similarly, when
\begin{align}\label{eq:xicond}
    \xi\leq-{\rm acosh}[\cosh(x)\cosh(y)],
\end{align}
is satisfied. Although this condition depends on the coefficients $\xi,x$ and $y$, one can verify that Eq.~\eqref{eq:xicond} is met for all ramps of the form $g(t)=g_f(1-(\tau_Q-t)^r/\tau_Q^r)$ with $r>0$ and $0\leq g_f<g_c=1$. In Fig.~\ref{fig6}(b) we show the numerically computed operator norm $||\mathcal{U}(\tau_Q)||=e^{\xi+\beta}$ as a function of $\tau_Q$ for a linear ramp $r=1$, ending far and close to the critical point.



%

\end{document}